\documentclass[prl,twocolumn,showpacs,amsmath,amssymb,epsfig]{revtex4-1}
 
\usepackage{graphicx}
\usepackage{dcolumn}
\usepackage{bm}
\usepackage{mathrsfs}

\usepackage{natbib}
\usepackage[text={7in,9.5in},centering]{geometry}

\usepackage{hyperref}
\usepackage{url}

\usepackage{epsfig}
\usepackage{amsmath}
\usepackage{amssymb}
\usepackage{textcomp}

\usepackage{color}
\usepackage{float}

\usepackage{stackengine}
\usepackage{verbatim}
\begin{document}

\title{Measuring the lifetime of the X17 particle}
\author{A.J. Krasznahorkay}
\email{kraszna@atomki.hu}
\author{A. Krasznahorkay}
\author{M.~Csatl\'os}
\author{M.~Begala}
\author{A. Krak\'o}
\author{N.J. Sas}
\author{J. Tim\'ar}
\author{I. Vajda}
\affiliation{Institute for Nuclear Research  (HUN-REN ATOMKI),
  P.O. Box 51, H-4001 Debrecen, Hungary}


\begin{abstract}
The angular correlation of e$^+$e$^-$ pairs in the
$^3$H(p,e$^+$e$^-$)$^4$He nuclear reaction with a proton energy of
E$_p$= 900~keV was investigated. The main features of the spectra can
be understood if we consider the creation of external pairs created by the
$\gamma$-rays on the 0.4~mm thick Mo backing of the target following
direct proton capture by $^3$H and the e$^+$e$^-$ pairs originating
from the internal pair formation process of the same
reaction. However, these processes cannot explain the peak observed in
the angular correlation spectra around 110$^\circ$, which was
previously interpreted as the production and decay of a hypothetical
X17 particle. In the present work, we measured the lifetime of the
hypothetical X17 particle through its flight distance, using thin
detectors positioned closely behind the target.  In the case of a
short-lived X17 particle, the resulting e$^+$e$^-$ pair must (partially)
pass through the target backing, undergoing multiple
scattering, leading to the observed peak in the angular correlation
spectrum to be spread out. 
We did not observe a broader than expected peak in our angular
correlation spectrum. This would indicate that
a large fraction of the hypothetical X17 particles
could pass through the 0.4~mm thick backing and only then decay into e$^+$e$^-$ pairs.
Accordingly, the decay length would have to be greater than 0.4~mm,
giving a lower limit of about 2~ps for their lifetime.
For larger decay
lengths this result can be combined with the information provided by
two thin plastic scintillation detectors placed behind the target.
From such a combined analysis we obtained a model independent
$\tau= 4.9 \pm 1.2$~ps for the lifetime of the X17 particle.
\end{abstract}
\pacs{23.20.Ra, 23.20.En, 14.70.Pw}

\maketitle

\section{Introduction}

Our first experimental results on the electron-positron decay of a
hypothetical particle were observed during the internal pair creation
study of the 18.15 MeV transition of the $^8$Be nucleus
\cite{kra16}. The first theoretical interpretation of the particle
gave a huge boost to this research \cite{fe16,fe17}.

This particle was named X17 in the literature. The electron-positron
decay of the particle was later also detected in the high-energy
transitions of the $^4$He \cite{kra21} and $^{12}$C \cite{kra22}
nuclei. The experimental and theoretical results of the X17 research
were summarized in 2023 \cite{al23}.

Later on, our results from the $^8$Be measurement were also confirmed
by measurements with another e$^+$e$^-$ spectrometer \cite{anh24}.

The decay of the X17 particle with both double $\gamma$-rays and e$^+$e$^-$
pairs was also observed with approximately the same intensity during
the collision of high energy deuteron (3.8 GeV/c) with a copper
target \cite{ab24,ab26}.

Among particle physics experiments, only the PADME collaboration
observed a signal for the X17 particle with a 2 $\sigma$ local
confidence \cite{kos26} .

However, in high-energy ($>$GeV) particle physics experiments, this
particle has not yet been observed. These measurements usually
investigate the decay of very short-lived particles ($<< $1 ps) that
decay in the detectors despite their very large time dilation. The
decay of long-lived particles may be invisible in these
experiments \cite{an21} . According to Feng et al. \cite{fe16,fe17},
the allowed X17-electron coupling constant is
$4.5\times10^{-5}<\epsilon<5\times10^{-4}$, and the allowed range for
its lifetime is 0.07 $<\tau<$ 8 ps.

Such longer-lived particles, the axions, have been predicted
theoretically \cite{do78}, but have not yet been detected. However, there have
been several suggestions that the X17 particle could also be an axion
or an axion-like particle \cite{el16,al18}.

Ellwanger and Moretti have proposed another possible explanation of
the experimental results in terms of a light pseudo-scalar particle
\cite{el16}. Based on the quantum numbers of the  $^8$Be states, the X17
boson could indeed be a J$^\pi$ = 0$^-$ pseudo-scalar particle if it were
emitted with orbital momentum L = 1.

Alves and Weiner \cite{al18}, Alves \cite{al21} and Liu \cite{liu21} have
reexamined the
experimental constraints on QCD axions in the {\it O}(10 MeV) mass
window. Of particular interest is the finding of a variant of the
axion model that remains compatible with the existing constraints.

Based on the published formulas \cite{do78, el16,al18,liu21}, the
partial lifetime of the electron-positron decay of the X17 particle,
assumed to be an axion, can be obtained as 3.5~ps, while the partial
lifetime of the two gamma decays can be obtained as 6.1 ps. However,
assuming a Vector Boson, this lifetime is expected to be several
orders of magnitude shorter.

Interest in the X17 particle has increased significantly in the past
year. We received several citations to our articles.
Perhaps one of the most important is the recent result of the FASER
collaboration \cite{fa26} on the coupling constant of the X17 vector
boson to electrons. The collaboration managed to exclude the region
$6\times10^{-5} <\epsilon_e < 1.2\times10^{-4}$, which corresponds to
the time range 1$<\tau <$4.5 ps.

The aim of the present measurement is to determine the lifetime of the
X17 particle. On one hand to decide why it has not been detected
in particle physics measurements, and on the other to understand
the nature of the particle.

\section{Experimental instruments and methods}

In the present work, the hypothetical X17 particle was produced and
its lifetime determined in the $^3$H(p,$\gamma$)$^4$He reaction in
Debrecen, using a 900~keV proton beam generated by the 2~MV Tandetron
accelerator of the HUN-REN ATOMKI. This reaction occurs through both
direct and resonant capture and excites the overlapping J$^\pi$ =
0$^+$ first and J$^\pi$ = 0$^-$ second excited states in $^4$He
\cite{ha95,ti92}. We have previously observed an anomaly in the
e$^+$e$^-$ spectra of this reaction, which can be interpreted using
the production and decay of the X17 particle \cite{kra21}.

The $^3$H atoms were absorbed by a 4.2~mg / cm$^2$ thick Ti layer, which
was evaporated onto a 0.4~mm thick molybdenum disk with 30~mm diameter.
The density of the $^3$H atoms was $\approx$ 10$^{20}$
atoms/cm$^2$. The disk was cooled to liquid nitrogen temperature to
prevent the desorption of $^3$H. In such a thick target and backplate,
the proton beam stopped completely. The $^3$H target was bombarded
with a typical proton beam of 1.2~$\mu$A for approximately 300 hours.

\begin{figure}[htb]
  \begin{center}
    \includegraphics[scale=0.30]{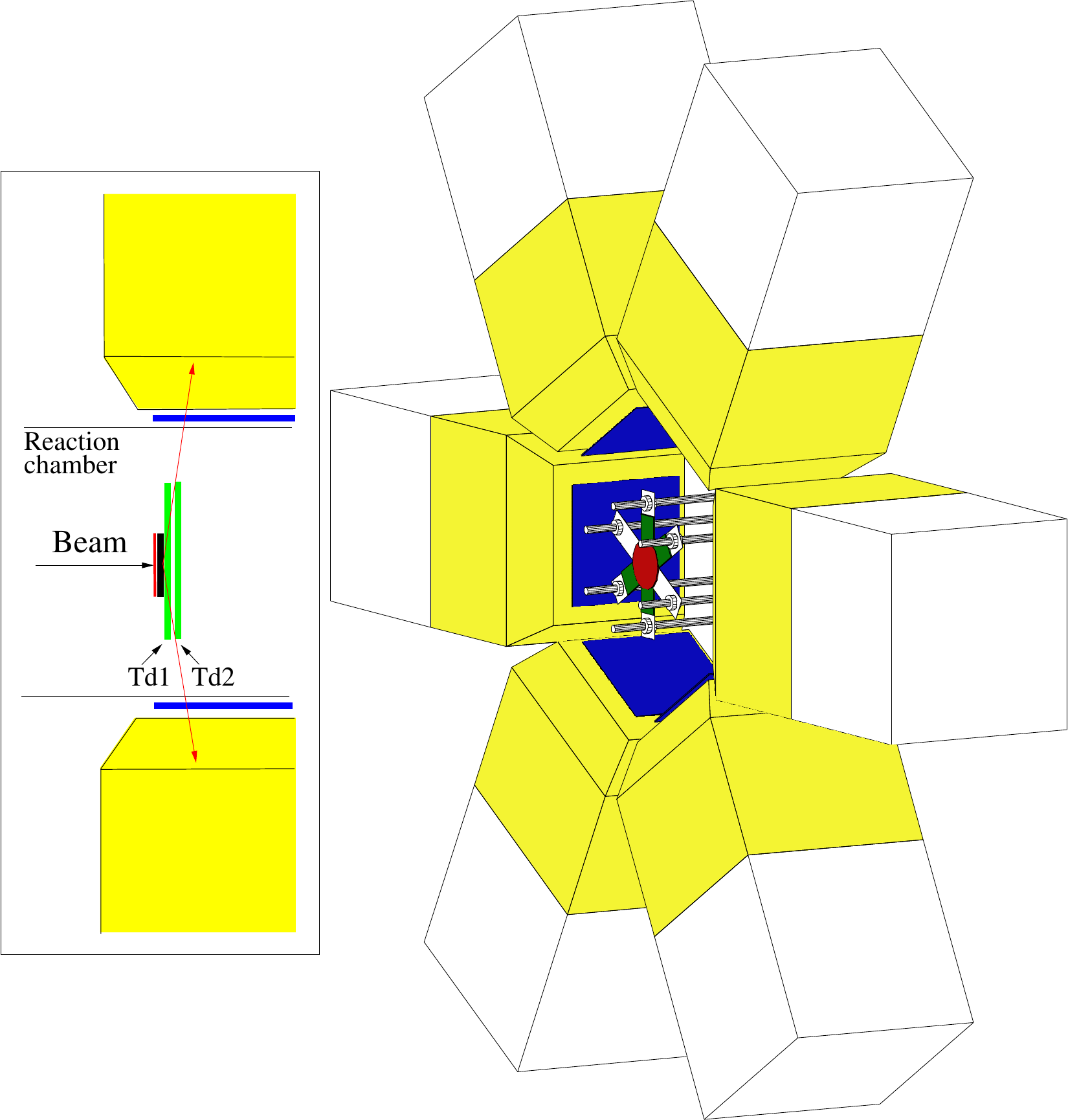}
  \end{center}
  \vspace{-0.5cm}
  \caption{Schematic diagram of our experimental setup. The target is
shown in red, its Mo backing in black, the thin plastic scintillators behind the target in
green, the DSSD detectors in blue, the plastic scintillators measuring
the total energy of the e$^+$ and e$^-$ particles in yellow, and the
associated light guides in white.}
 \label{fig:setup}
\end{figure}

The e$^+$e$^-$ pairs emerging from the target were detected with the
latest version of our spectrometer \cite{sas26}.  In the present
experiment, the target was placed at the front edge of the DSSD
detectors of the COPE (COmpact Positron Electron) spectrometer, as
shown in Figure~\ref{fig:setup}. The protons coming from the left first reach the
$^3$H target absorbed in the titanium layer, initiating nuclear
reactions. However, in order for an e$^+$e$^-$ pair thus produced to
enter the COPE spectrometer, it must first pass through the 0.4~mm
thick Molybdenum backplate of the target, while suffering significant
multiple scattering.

In addition, two $1\times10\times30$~mm$^3$ thick plastic
scintillators with SiPM readout (MICROFC-SMTPA-60035-GEVB) were placed
behind the backplate, as shown in Figure~\ref{fig:setup}. In the following, we will refer
to them as target detectors.

In order to reduce the cosmic-ray background, an active
shield was installed above the e$^+$e$^-$ spectrometer,
constructed from 12 pieces of 1.0~cm thick, 4.5~cm wide and 100~cm
long plastic scintillators. Half of the yield of the cosmic rays could
be suppressed this way.

The basic idea of the experiment was that if an X17 particle was
produced in the above reaction with a long enough lifetime that its
decay length would be comparable to the target backing's thickness of
0.4~mm, then since the X17 particle would not interact with the
backing, some of the e$^+$e$^-$ pairs would be produced 'behind' the backing
and reach the detectors unimpeded by the target backing.

\section{Simulations}

\begin{figure}[htb]
  \begin{center}
    \includegraphics[scale=0.4]{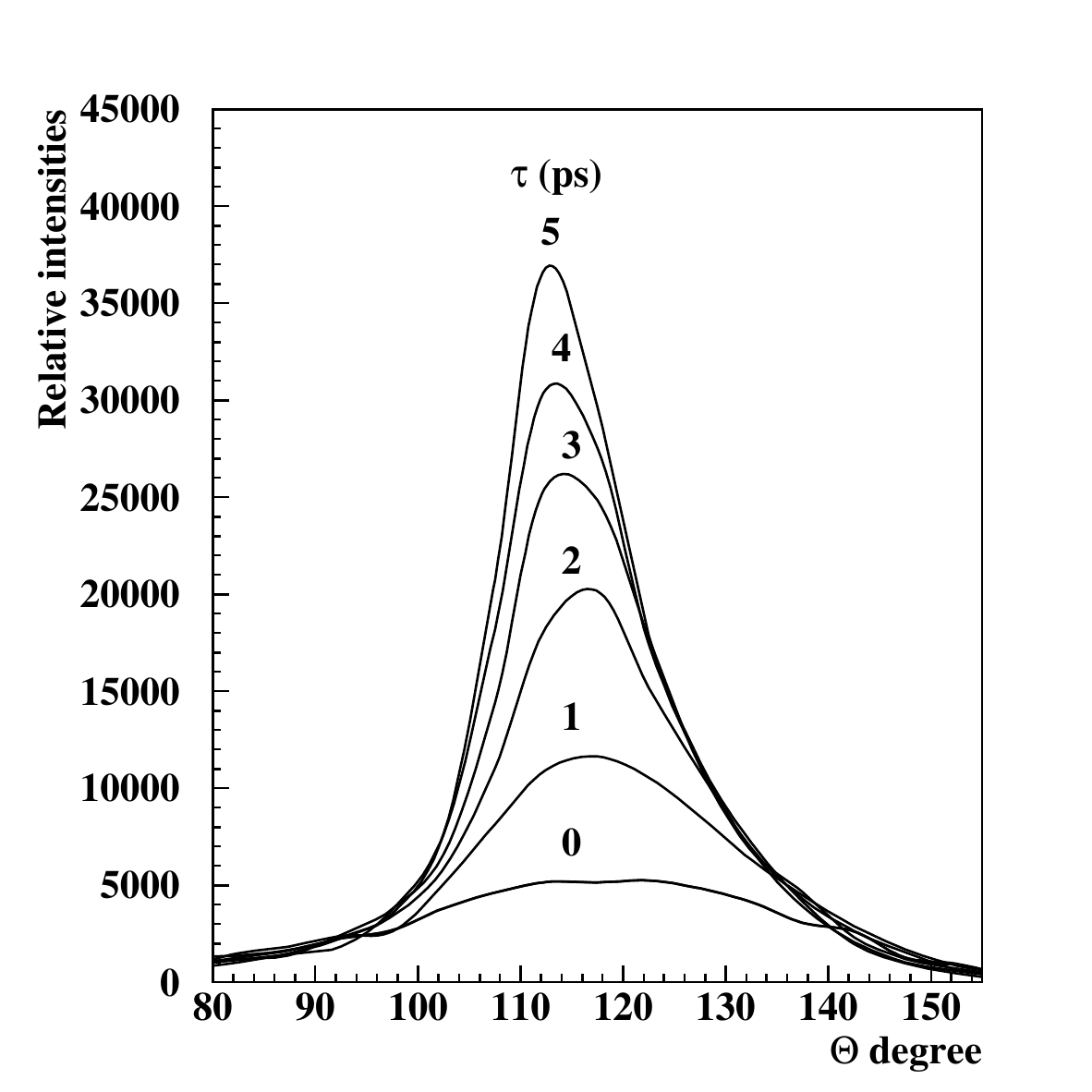}
  \end{center}
  \vspace{-0.5cm}
  \caption{Angular correlation of particles produced in the nuclear
reaction and decaying into electron-positron pairs. The assumed
lifetimes of the X17 particle from zero to 5~ps are shown in the
figure.}
  \label{fig:ang-plot}
\end{figure}

Detector simulations for the experiment were performed with the setup
described in \cite{kra21,sas26}. The diameter of the beam-spot on the
target (4~mm) was also taken into account.
The event generation code for the
hypothetical X17 boson was extended to choose a lifetime for the boson
according to an exponential distribution with a configurable $\tau$ time
constant.  The production vertex of the generated e$^+$e$^-$ pair was set
accordingly for the subsequent detector simulation.
The relevant results of the simulations are presented in Figures \ref{fig:ang-plot},
\ref{fig:sume-exp-simu}, \ref{fig:ang-cosm-subt-plot} and \ref{fig:ang-exp-simu}.

Figure~\ref{fig:ang-plot} clearly shows that while at $\tau$ = 0~ps the X17 angular
correlation peak is completely blurred by scattering on the Mo
backplane, for longer lifetimes the X17 peak becomes increasingly
sharper as more and more X17 particles pass through the backing and
only then decay.

\section{Experimental Results}

Both the energy sum spectra of the e$^+$ e$^-$ pairs measured by the
telescopes and their angular correlations determined by the DSSD
detectors were analysed. For real “signal” events, we always required
that the energy of the e$^+$e$^-$ pairs should match the transition
energy we want to investigate.

Since the counting rates in the detectors were low ($\approx$150~Hz in
scintillators and $\approx$25~Hz in DSSD detectors) and the coincidence
time window was sharp (10~ns), the effect of random coincidence was
taken to be negligible. In the following, only the real coincidence gated spectra
are presented.

\begin{figure}[htb]
  \begin{center}
    \includegraphics[scale=0.4]{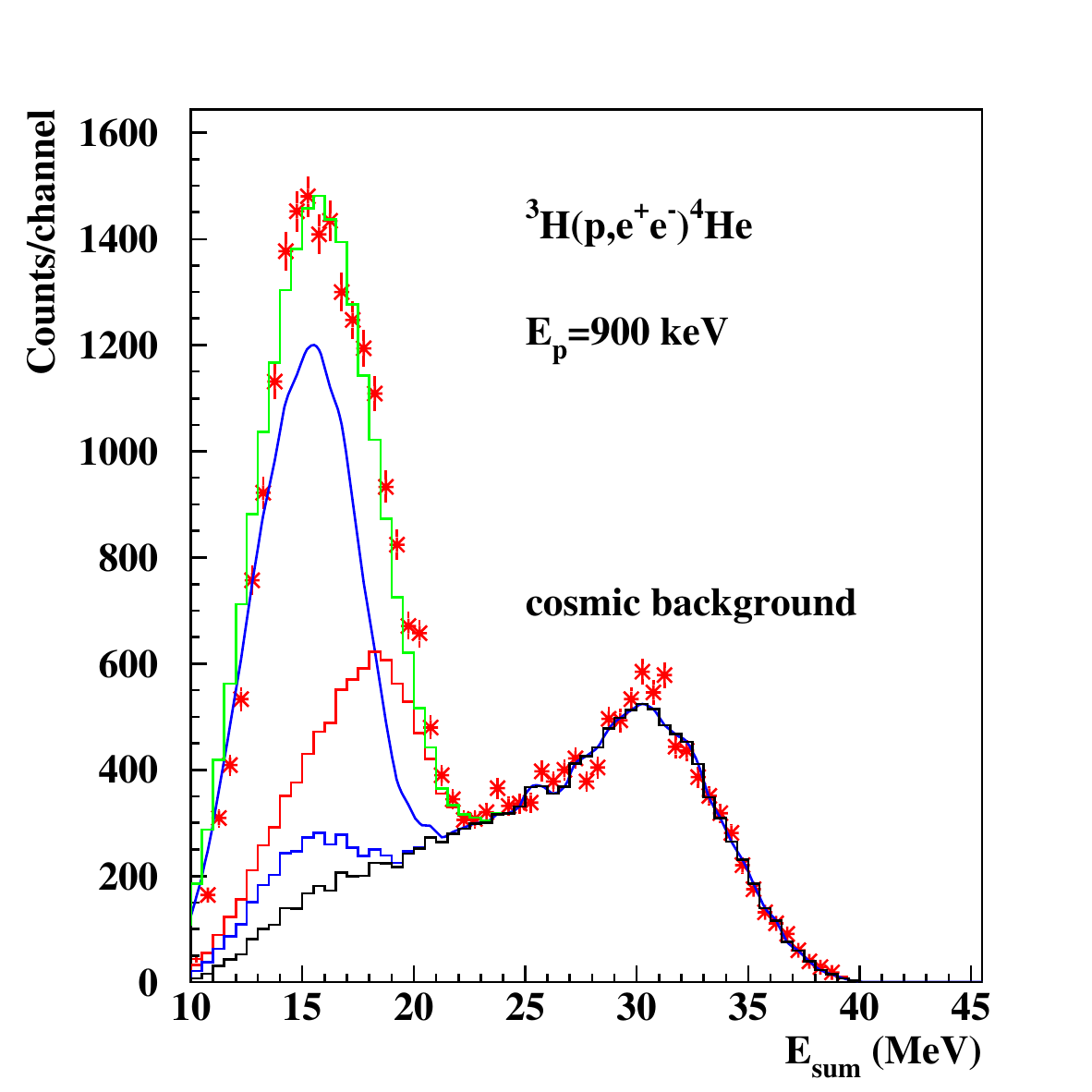}
  \end{center}
  \vspace{-0.5cm}
  \caption{Sum energy spectra measured in-beam (red stars with error
    bars) and off-beam (black histogram) normalized to the in-beam
    spectrum. The simulated external pair spectrum created in the
    backing of the target is shown as a blue curve, while the
    corresponding internal pair spectrum of the E1 radiation is shown
    in blue histogram. The simulated spectrum of an X17 particle with
    a lifetime of $\tau$=10~ps is shown in red color. The sum of the
    simulations is presented in green color.}
  \label{fig:sume-exp-simu}
\end{figure}

In the present case, the energy sum spectra of the e$^+$ e$^-$ pairs
collected by all combinations of telescope pairs have a relatively bad
energy resolution, caused by the thick target backing, as shown in
Figure~\ref{fig:sume-exp-simu}. The energy resolution of the telescopes with thin targets was
FWHM$<$1~MeV.

The cut below 10~MeV is caused by the high CFD discriminator level.
The broad peak observed at around 16~MeV is basically created by the
total energy of the e$^+$e$^-$ pairs created by the intense
$\gamma$-rays produced in the direct capture of the proton on $^3$H,
by external pair creation from the thick Mo backing of the target.

The energy sum peak of the e$^+$e$^-$ pairs coming from the internal conversion
of the above E1 transitions and from the decay of the X17 particles has a much
smaller intensity and can hardly be distinguished from that of the external pairs.

On the high-energy side, simulations assuming only external
and internal pair creation cannot correctly interpret the peak
shape. However, if we assume that a long-lived particle was produced,
which passed through the backing of the target and only then decayed, thus
preserving its full energy, then the discrepancy seems to be
understandable. Figure~\ref{fig:sume-exp-simu} shows the results of a simulation for a $\tau=$10~ps
lifetime X17 particle on the red histogram.

Cosmic background spectra were recorded both before and after the
in-beam experiment.  The broad peak created by the cosmic rays is
clearly separated.

Although it is centered around 32~MeV, the
low-energy tail of the distribution reaches our region of interest and
causes background events. Such a background was subtracted out, by using the
ratio of the cosmic-ray peaks in the in-beam and off-beam energy-sum spectra,
shown in Figure~\ref{fig:sume-exp-simu}.

\begin{figure}[htb]
  \begin{center}
    \includegraphics[scale=0.4]{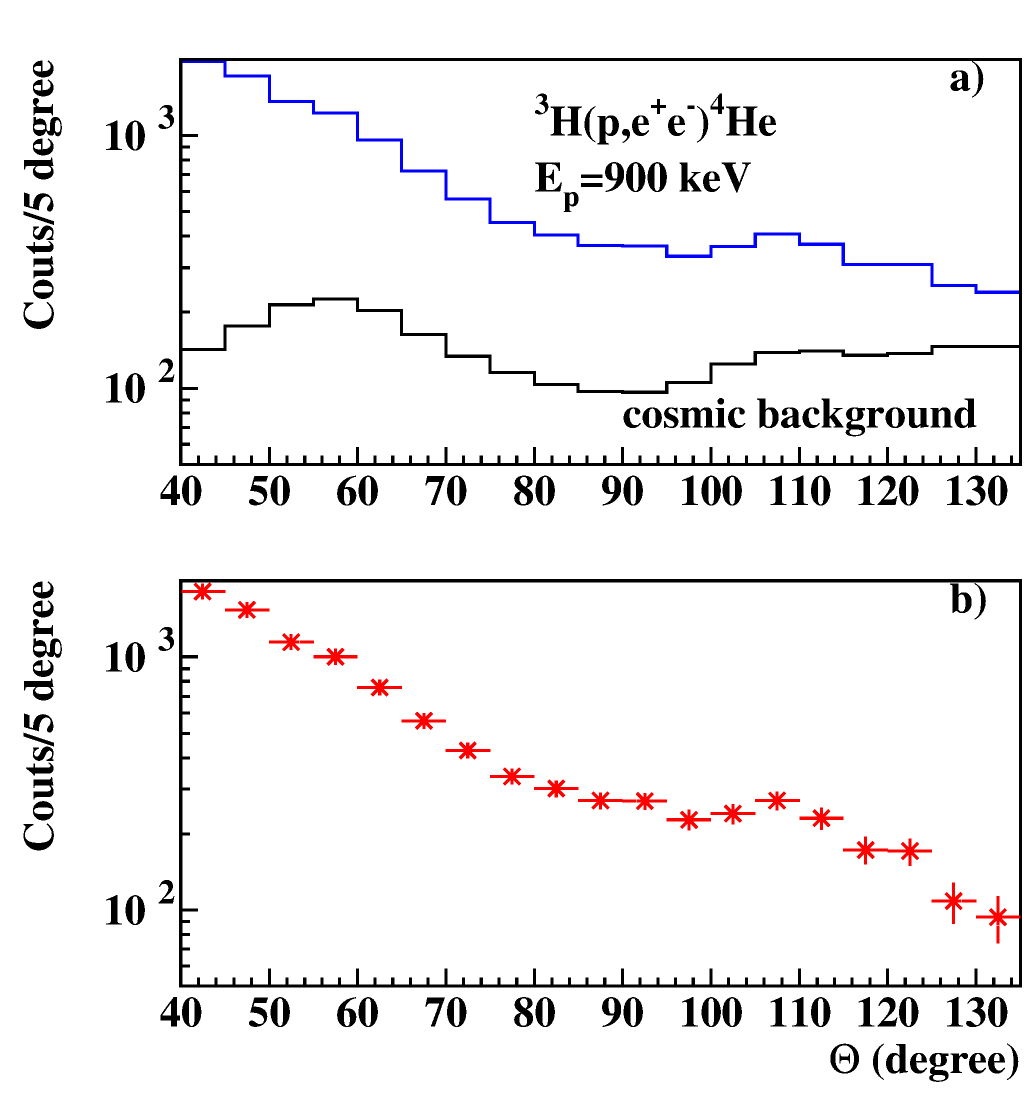}
  \end{center}
  \vspace{-0.5cm}
  \caption{In-beam and offline angular correlations (4a) and their difference (4b). See explanation in the text.}
  \label{fig:ang-cosm-subt-plot}
\end{figure}

The in-beam and off-line angular correlations obtained after gating
the total energy spectrum with 14$<E_{sum}<21$~MeV are shown in Figure~\ref{fig:ang-cosm-subt-plot}.a,
while their difference is shown in Figure~\ref{fig:ang-cosm-subt-plot}.b.

\begin{figure}[htb]
  \begin{center}
    \includegraphics[scale=0.4]{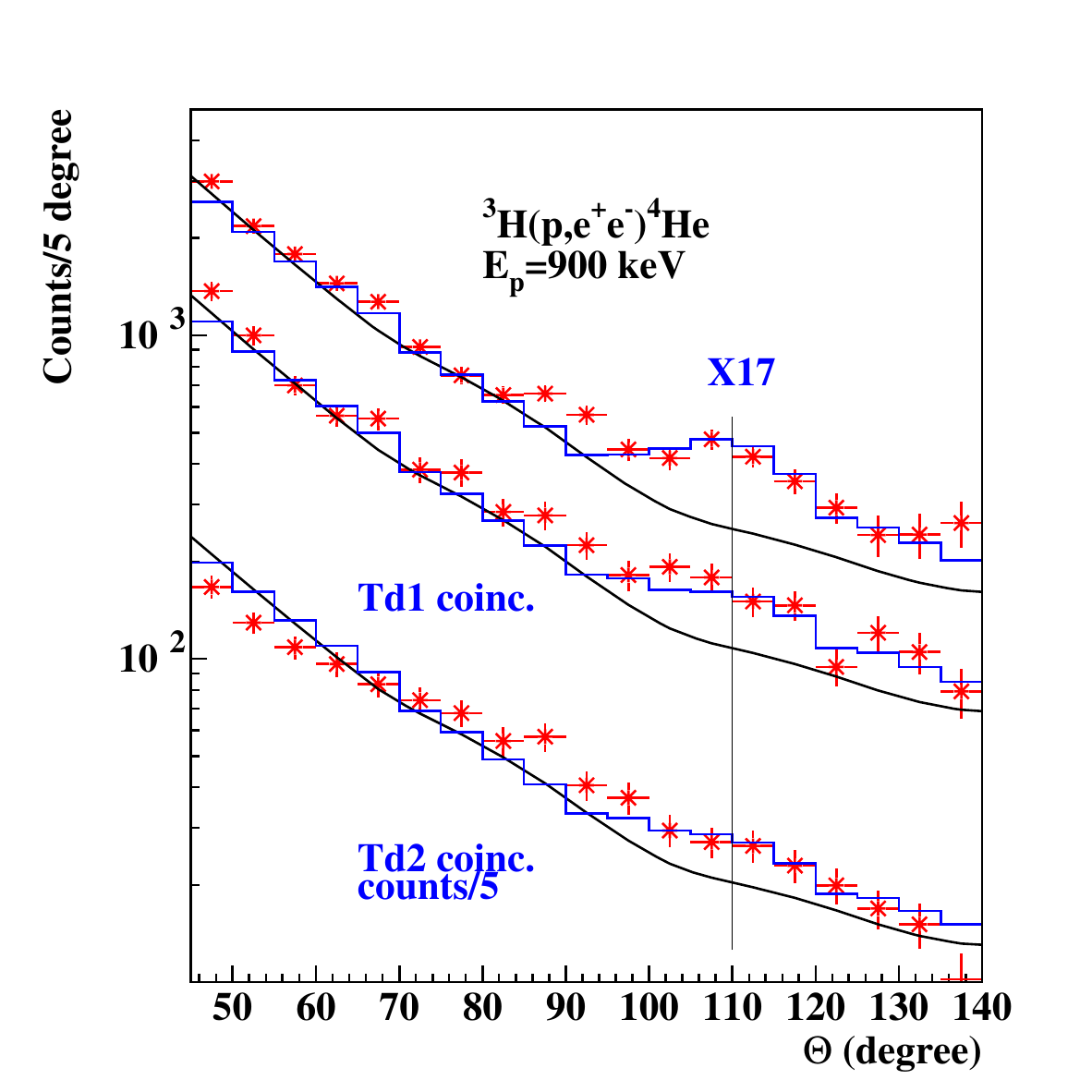}
  \end{center}
  \vspace{-0.5cm}
  \caption{Efficiency corrected angular correlations measured without
    target detector coincidences, and with target detector
    coincidences.}
  \label{fig:ang-exp-simu}
\end{figure}

Figure~\ref{fig:ang-exp-simu} shows the angular correlation of e$^+$e$^-$ pairs corrected for the spectrometer
efficiency. This efficiency was determined both experimentally in a
similar way as described previously in Refs.~\cite{kra21,sas26} and by
simulations. Good agreement (within a few percent) is obtained between the two.

The low-angle part of the obtained distribution
can be interpreted as the sum of the external pair production (EPC) on
the backing of the target and the internal e$^+$e$^-$ pairs
originating from the E1 transition. According to the theoretical work
of Viviani et al., (Fig.~9 in Ref.~\cite{vi22})
the E0 transition which can be created
from the decay of the first 0$^+$ state to the ground state of $^4$He
is expected to be 100 times weaker.  At $\Theta\approx$ 110~degrees,
the anomaly attributed to the X17 particle appeared, which we have
already observed previously \cite{kra21}. Moreover, the width of the
peak approximately corresponds to the width of the peak observed in
our previous work, which suggests that the X17 particle passed through
the backing of the target before decaying.
In such a case the lifetime should be longer than 2~ps, as suggested by
the simulations displayed in Figure~\ref{fig:ang-plot}.

The full blue curves in Figure~\ref{fig:ang-exp-simu} show the results of the simulations
assuming $\tau$= 5~ps for the lifetime of X17. 

\begin{figure}[htb]
  \begin{center}
    \includegraphics[scale=0.4]{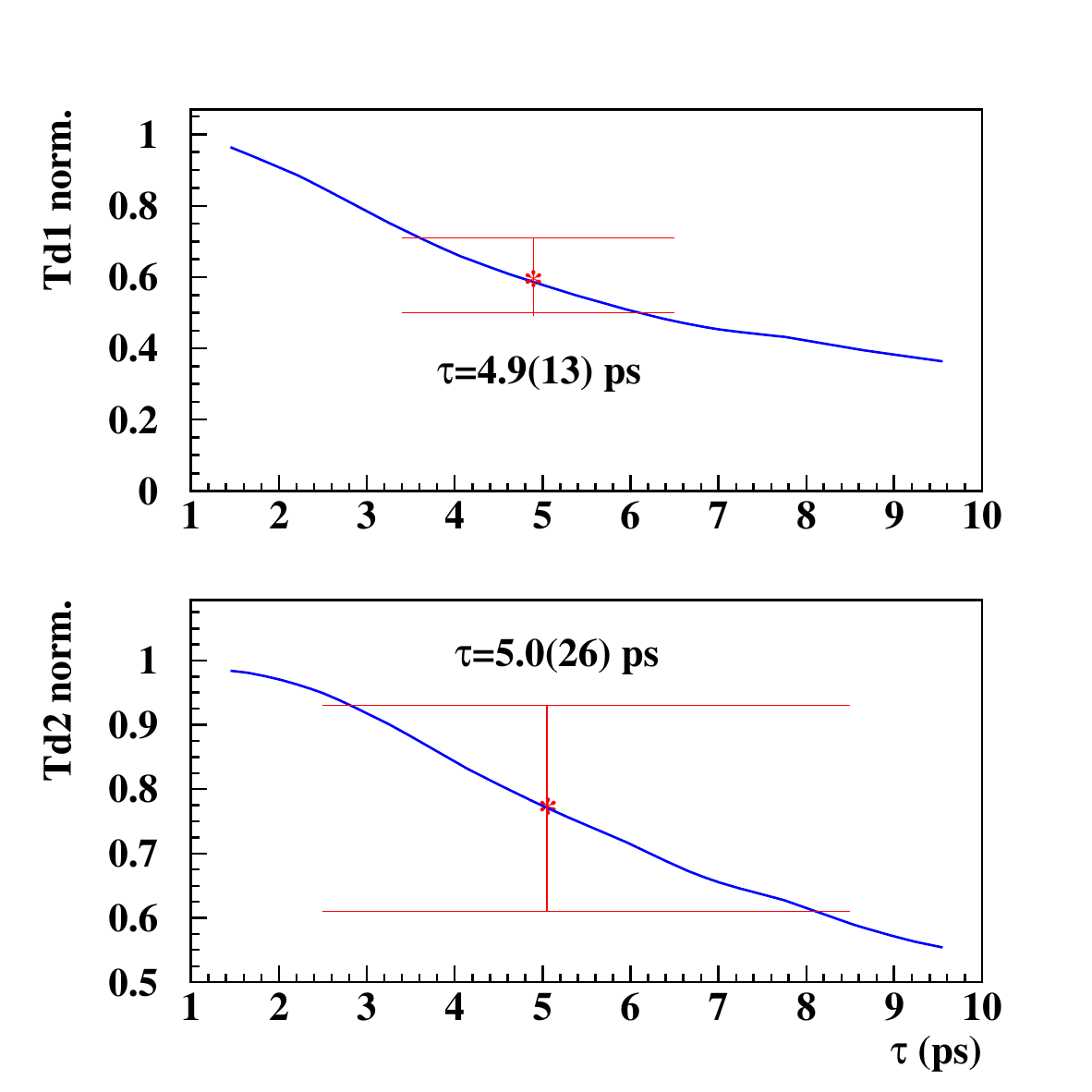}
  \end{center}
  \vspace{-0.5cm}
  \caption{Comparison of the simulated (curves) and experimental normalised
    intensities of the anomalies observed in coincidence with the two target
    detectors.}
  \label{fig:tau-large-range}
\end{figure}

To determine longer lifetimes, we also utilized coincidence measurements performed with the target detectors. We conducted simulations of the expected X17 anomalies as a function of the particle's lifetime for three scenarios:
the ungated case (Td0),
the case gated by the first target detector (Td1),
and the case gated by the second target detector (Td2).
The resulting distributions were integrated over the angular range $100^\circ < \Theta < 125^\circ$ for all three scenarios; subsequently, we calculated the ratios $Td1/Td0$ and $Td2/Td0$. These ratios are plotted as a function of lifetime in Figure ~\ref{fig:tau-large-range} .


For the three experimental angular correlations shown in Figure~\ref{fig:ang-exp-simu}, the intensity of
the anomaly (the decay of the X17 particle) was obtained by
integrating the background-subtracted experimental data in the same range
$100<\Theta<125$ degrees. 

The intensities obtained in coincidence with the target detectors were
then corrected by the efficiency of the detectors, which was
determined from the responses of the detectors to external pairing in
the range of $50<\Theta<90$ degrees.

The value and error of the lifetime are determined from
the comparison of the simulated (curves) and experimental normalized
intensities of the anomalies observed in coincidence with the two target
detectors as shown in Figure~\ref{fig:tau-large-range}.
The average of the lifetimes obtained for the two target detectors was as follows:
$\tau=4.9~\pm~1.2$~ps.

Early experiments, like the KEK and the Orsay experiment \cite{ko86,da89}
as well as the E141 experiment \cite{ri87}, do not
provide any exclusion for an X17 particle with a lifetime
in the $1<\tau<10$~ps range.

This lifetime is long enough that, considering the enormous time
dilation that occurs in high-energy particle physics experiments, X17
particles would fly out of the detectors, which could explain the negative results of
these experiments.

This value, despite the negative results of the recent FASER
experiment \cite{fa26} (exclusion limit for the vector X17 particle
is: $6\times10^{-5} <\epsilon_e < 1.2\times10^{-4}$), still consistent
with the range given by Feng \cite{fe16,fe17}
$4.5\times10^{-5}<\epsilon_e<5\times10^{-4}$ for the protophobic
vector boson.

Our measurement also agrees with the predicted lifetime for the
QCD axion \cite{do78} ($\tau= 3.5$~ps) and with some axion-like particles
\cite{el16, al18, al21, liu21}.

\section{Summary}

The angular correlation of the e$^+$e$^-$ pairs originating from the
$^3$H(p,$\gamma$)$^4$He nuclear reaction was investigated at E$_p$=900~keV.
The aim of the experiment was to measure the lifetime of the
previously observed hypothetical X17 particle. The anomaly previously
observed at 110~degrees in the angular correlation spectrum also
appeared in the present experiment with approximately the same
width, despite the fact that in the present experiment the e$^+$e$^-$
pair had to pass through a 0.4~mm thick Mo target backing before being
detected in the e$^+$e$^-$ spectrometer. This suggests that a
significant fraction of the X17 particles passed through the backing
and decayed only afterwards. By analyzing the shape of the anomaly, we
gave a lower limit for the lifetime of the X17 particle, $\tau>2$~ps.
The precise determination of the lifetime was performed using thin
plastic scintillators placed behind the target. The resulting
$\tau=4.9 \pm 1.2$~ps corresponding to $\epsilon_e = 5.7 \times10^{-5}$,
is consistent with all recent exclusions including the results of the NA64
\cite{ba18,an21} and the FASER \cite{fa26} collaborations.

\section{Acknowledgements}
We wish to thank M.N. Harakeh and B. \'Ujv\'ari for reading the manuscript and for the many useful discussions.
We wish to thank G. Hegyesi and P. Heim for the electronic design of the SiPM readout of the target detectors.  This work has been
supported by the Hungarian GINOP-2.3.3-15-2016-00034 and
GINOP-2.3.3-15-2016-00005 grants.

\end{document}